\documentclass[pre,aps,onecolumn,superscriptaddress,notitlepage,floatfix,nofootinbib]{revtex4-2}
\usepackage{amsmath,amssymb,mathtools,graphicx}
\usepackage[colorlinks=true,linkcolor=blue,citecolor=blue,urlcolor=blue]{hyperref}

\usepackage{color}

\newcommand{\dd}{\mathrm d}
\newcommand{\R}{\mathbb R}
\DeclareMathOperator{\Li}{Li}
\DeclareMathOperator{\erf}{erf}

\begin{document}
\title{Large deviations of nonstationary mass transfer in a weakly asymmetric zero-range process: an exact inverse-scattering solution}
\author{Baruch Meerson}
\email{meerson@mail.huji.ac.il}
\affiliation{Racah Institute of Physics, Hebrew University of Jerusalem, Jerusalem 91904, Israel}
\date{}
\begin{abstract}
We study nonstationary mass-transfer fluctuations in a one-dimensional weakly asymmetric zero-range process with occupation-dependent directional hopping. Initially, \(N\gg1\) particles are released at a single lattice site. We choose the microscopic rate asymmetry parameter to scale as \(N^{-1}\) and consider long observation times \(T\gg1\), measured in microscopic diffusion units. We derive a fluctuating-hydrodynamic description of the microscopic process in terms of
a stochastic Burgers equation with conservative noise whose amplitude is proportional to the square root of the density.
Although the relative microscopic rate asymmetry becomes small as the particle cloud spreads, nonlinear advection remains relevant on the macroscopic scale. Employing macroscopic fluctuation theory (MFT), we determine the complete large-deviation statistics of the fraction of particles transferred to the right of the release point. The MFT equations form the integrable Levi system, enabling an exact solution by the inverse scattering method.
This yields explicit exact expressions for the cumulant generating function and rate function of the mass-transfer statistics. The cumulant generating function has a Poisson-binomial form and obeys an exact duality under the exchange of the asymmetry parameter and the parameter conjugate to the transferred mass. The analytical results are in good agreement with numerical solutions of the MFT equations. 
\end{abstract}
\maketitle

\section{Introduction}\label{sec:intro}

Consider a macroscopic cloud of particles which spreads due to diffusion and a systematic drift following a localized release.
How likely is the cloud to spread very unevenly, for example leaving almost all its mass on one side of the
release point in a one-dimensional setting? A directional bias makes this question even more interesting:
fluctuations can enhance the imbalance favored by the drift or drive mass
transfer against it. Such rare events probe the system in ways
that the typical, Gaussian fluctuations cannot capture.

Macroscopic fluctuation theory (MFT) provides a general and versatile framework for
calculating transport statistics in diffusive many-particle
systems~\cite{MFT,Derrida2007}. Starting from fluctuating
hydrodynamics (FHD)~\cite{Spohn}, the MFT expresses the probability of an atypical
mass or energy transfer through an optimal, that is, most likely, history of the density and
current. The corresponding variational problem yields coupled nonlinear
Hamilton equations for the density and a conjugate field, with boundary
conditions imposed at two different times: the initial time and the observation time. 
Exact
solutions of the full fluctuation problem in such a macroscopic time-dependent setting are rare and particularly
valuable. 

The study of integrated-current large deviations in nonstationary diffusive lattice gases was initiated by Derrida and
Gerschenfeld~\cite{DG1,DG2}. In their first paper~\cite{DG1}, they used the Bethe ansatz to obtain the exact current statistics
of the symmetric simple exclusion process (SSEP) with a step initial density profile. In the follow-up paper~\cite{DG2}, they formulated the problem
within MFT for a broad class of diffusive lattice gases. 

Following these works, perturbative and asymptotic methods and numerical solutions within the MFT provided results for
nonstationary statistics of integrated current for different lattice gases.
Krapivsky and Meerson~\cite{KM2012} developed a perturbation theory
in the conjugate parameter $\lambda$ around the deterministic
evolution, see also Ref.~\cite{KMS}. The first-order corrections to the optimal fields determine the current variance.
In the limit of very large currents, Meerson and Sasorov~\cite{MS2014} identified two universality classes of lattice gases,
termed elliptic and hyperbolic. For the elliptic class, which includes the SSEP, diffusion can be neglected to leading order, reducing the MFT equations to an effective inviscid hydrodynamics. This approach yielded exact leading-order results for the extreme-current statistics of the SSEP~\cite{MS2014,VMS2014}. For the hyperbolic class, which includes the Kipnis-Marchioro-Presutti (KMP) model~\cite{KMP}, diffusion remains essential  even at arbitrarily large currents, as extreme mass or energy transfer is realized by propagating narrow pulses which are controlled by a balance between the nonlinearity and diffusion.  In the KMP model, this understanding led to an
asymptotic theory based on a slowly evolving pair of coupled
traveling pulses, or a ``doublon'', in the density and the gradient
of the conjugate field~\cite{MS2013,BSMJSTAT,SMS2026}.

More recently, the inverse scattering method (ISM), see e.g. Refs.~\cite{AblowitzSegur,NMPZ}, has enabled
exact solutions of selected time-dependent MFT problems and related
weak-noise problems in other areas. The ISM-based results include the weak-noise theory of the Kardar–Parisi–Zhang equation~\cite{KLDKPZ1,KLDKPZ2} and nonstationary integrated-current statistics and related quantities in two widely studied lattice gases: the KMP model, for which heat-transfer statistics were obtained in Refs.~\cite{BSM,BSMJSTAT}, and the SSEP~\cite{MMS}. The latter paper reproduced the previous Bethe-ansatz-based results \cite{DG1}. The ISM also yielded complete nonstationary mass-transfer statistics for the simple inclusion process~\cite{BM2024}. Further applications include the statistics of diffusion in a time-dependent random field: Krajenbrink and Le Doussal calculated
the large deviations of the sample-to-sample fluctuations of the
cumulative distribution of a tracer's position~\cite{KLD2023}.
The weak-noise theory of the semi-discrete O'Connell--Yor polymer
has also been solved by ISM, yielding the large-deviation rate
function of its free energy~\cite{KLDOY2024}.

Mallick, Moriya, and Sasamoto~\cite{MMS2024} extended their
ISM solution for the SSEP~\cite{MMS} to tagged-particle large deviations,
recovering the previously known microscopic Bethe-ansatz result~\cite{IMS2017,IMS2021}.
Very recent extensions include an ISM solution for current fluctuations
in the multispecies SSEP~\cite{Cantini2026} and a nonisospectral
scattering approach to annealed current fluctuations across a
circular boundary in the two-dimensional SSEP~\cite{Li2026}.
MFT can also address time-integrated observables, such as the local time of a lattice gas~\cite{SM2024}. Very recently,
Meerson and Smith solved the latter problem exactly by ISM for the SSEP starting
from a uniform state~\cite{MSLocalTime}. The choice of observable and initial preparation in all these examples is crucial: even when the MFT equations are integrable, the problem-specific initial and terminal conditions often present the main obstacle to an exact solution.
 
Transport asymmetry in the form of a systematic drift need not destroy MFT integrability. For noninteracting random walkers, a constant drift velocity $v_0$ enters the FHD and the MFT equations as a linear advection term. Going
over to the frame moving with velocity $v_0$ eliminates this term. Measuring
the mass to the right of the origin in the laboratory frame then amounts
to measuring the mass to the right of $-v_0T$ in the moving frame.
The problem remains exactly solvable by the canonical Hopf--Cole
transformation~\cite{DG2}. The question becomes nontrivial for interacting particles, where the
advective current is nonlinear in the density. For one such model, the
weakly asymmetric exclusion process, Krajenbrink and Le Doussal obtained
exact current and tracer statistics; they also established
integrability for a wider class of driven models with quadratic
mobility~\cite{KLD2026}.

A particularly
close counterpart of the present problem is the recently solved problem of heat-excess statistics
for the weakly asymmetric KMP (WAKMP) model~\cite{WAKMP}.
Its FHD is a stochastic Burgers equation with
conservative multiplicative noise. The deterministic current contains a
quadratic advective term, and the mobility, which sets the current-noise
variance, is also quadratic in the energy density: $\sigma(\rho)=2\rho^2$.
The corresponding MFT equations are integrable but, for the localized-pulse
problem, a new ISM
calculation turns out to be unnecessary. This is because a remarkable nonlocal canonical
transformation, based on an exponential of the spatially integrated
energy density, removes the drive while preserving the action and
the form of both temporal boundary conditions~\cite{WAKMP}.
The transformation maps the entire problem onto the symmetric KMP
problem previously solved in Refs.~\cite{BSM,BSMJSTAT}, and the driven
rate function follows by a nonlinear change of the transferred-heat
variable. This unexpected simplification demonstrates the usefulness
of nonlocal transformations in transport large-deviation
problems within the MFT~\cite{MMS,Tailleur} and connects this approach to earlier
mappings between asymmetric and symmetric energy-exchange
models~\cite{Carinci}.

Here we consider a weakly asymmetric zero-range process (WAZRP). In a zero-range process, particles
hop individually between neighboring sites, with rates depending only on
the departure-site occupation number \cite{EH2005}. In the variant of the model we adopt here, particles hop independently to either neighboring
site at equal rates, with an additional leftward hopping rate
proportional to the number of particle pairs at the departure site.
Thus crowding strengthens the directional bias,
whereas at zero asymmetry the particles are just independent symmetric random
walkers. Zero-range processes in which the occupation dependence of the hopping rate differs between directions have been studied in connection with the existence of factorized stationary measures~\cite{GL2006,CM}. Our question concerns the nonstationary mass-transfer statistics
following a localized release of $N\gg1$ particles. 

To describe the spreading cloud of particles and its fluctuations at large scales, we develop
an FHD description of the microscopic process. 
We choose the coefficient of the additional leftward hopping rate
to scale as $N^{-1}$ and consider long observation times
$T\gg1$, measured in microscopic diffusion units.
The resulting continuum description has
constant diffusivity, a quadratic advective current, and a linear mobility
$\sigma(\rho)=2\rho$. The density dependence of the noise is the essential difference from the
WAKMP Burgers equation studied in Ref. \cite{WAKMP}: the noise amplitude here is proportional to
$\sqrt\rho$, rather than to $\rho$. This difference prevents us from
borrowing the WAKMP solution. Further, in this case, the exponential transformation of cumulative
density that removes the deterministic Burgers drift does not preserve the
noise term and action with linear mobility. The WAKMP canonical mapping
therefore does not reduce our fluctuation problem to its symmetric,
independent-walker counterpart. Although the deterministic Burgers equation is
linearizable by the Hopf--Cole transformation~\cite{Hopf,Cole}, and the
zero-asymmetry (that is, independent random walkers) MFT equations are also linearizable, neither 
observation solves the coupled driven problem.

Instead, here we observe that the MFT equations for this problem form the integrable Levi system \cite{Levi},
which makes it possible to exactly solve the mass-transfer statistics problem by the ISM. A gauge transformation
relates the pertinent Lax pair to the Ablowitz--Kaup--Newell--Segur (AKNS) scattering
problem~\cite{AKNS}. The localized initial density and terminal mass-transfer
constraint enable a scalar factorization and yield explicit
expressions for the mass-transfer statistics. We independently verify the mean and variance, recover the independent-particle limit, and find good agreement with direct numerical solutions of the MFT equations.
In contrast to the divergent endpoint actions in the KMP
heat-transfer problems \cite{BSM,BSMJSTAT,WAKMP}, the rate function here has finite endpoint limits,
with logarithmically divergent slopes as the transferred mass fraction approaches zero or one.
As we show, the cumulant generating function coincides with that of a Poisson-binomial
distribution, and it obeys an exact duality under the exchange of the
asymmetry parameter and the conjugate parameter. This duality reflects a
symmetry of the MFT boundary-value problem itself.

Here is a plan of the remainder of the paper. Section~\ref{sec:model} introduces the microscopic WAZRP and derives its
FHD. Section~\ref{sec:mft} formulates the MFT problem for the mass-transfer statistics,
and Sec.~\ref{sec:ism} presents its inverse-scattering solution.
Section~\ref{sec:statistics} gives the transfer statistics, their asymptotics,
and numerical verification. Section~\ref{sec:discussion} summarizes and discusses the main
results of this work. Technical details are included in the appendices. 
\section{Microscopic model and FHD}\label{sec:model}

\subsection{WAZRP}

We measure length in lattice spacings and microscopic time in units of
the inverse symmetric hopping rate. Consider $N$ particles on the one-dimensional integer
lattice, with occupations $n_i\geq0$, $\sum_i n_i=N$. Particles jump
individually from site $i$ to its nearest neighbors at the total rates
\begin{equation}
 c_{i,i+1}(n_i)=n_i,\qquad
 c_{i,i-1}(n_i)=n_i+\alpha n_i(n_i-1),
 \qquad\alpha>0.
 \label{eq:microrates}
\end{equation}
The linear terms describe independent symmetric random walkers. The extra
leftward rate is proportional to the number of on-site pairs:
particles at more populated sites have a stronger directional bias.
Both rates depend only on the departure-site occupation, hence the
zero-range terminology. We choose the bias to the left to match the sign of the
Burgers equation used below. The model with the extra rate to the right is
obtained by spatial reflection.
In the absence of asymmetry ($\alpha=0$), the hopping rates in both
 directions are proportional to the site occupation, so the model reduces
 to $N$ independent symmetric random walkers.

Initially all particles occupy the origin,
\begin{equation}
 n_i(t=0)=N\delta_{i0},\qquad N\gg1.
 \label{eq:microinitial}
\end{equation}
At observation time $T$ we measure the fraction of particles to the right of the origin,
$N^{-1}\sum_{i>0}n_i(T)$. We choose a weak-asymmetry regime by imposing the scaling
\begin{equation}
 \alpha=\frac{\kappa}{N},\qquad \kappa>0\text{ fixed}.
 \label{eq:weakchoice}
\end{equation}
By particle conservation, the final number on sites $i>0$ equals the net
integrated current across the bond $(0,1)$, since that half-lattice is
initially empty.

\subsection{Mean current and its fluctuations}

Let $\dd\mathcal J_i$ be the net number of particles crossing the bond
$(i,i+1)$ to the right during a short microscopic time interval
$\dd\tau$. 
The mean current is the difference of the rates in Eq.~(\ref{eq:microrates}), whereas its variance per unit
time is their sum \cite{Gardiner}:
\begin{align}
 \frac{\mathbb E[\dd\mathcal J_i\mid n]}{\dd\tau}
 &=n_i-n_{i+1}-\alpha n_{i+1}(n_{i+1}-1),
 \label{eq:microcurrent}\\
 \frac{\operatorname{Var}(\dd\mathcal J_i\mid n)}{\dd\tau}
 &=n_i+n_{i+1}+\alpha n_{i+1}(n_{i+1}-1).
 \label{eq:micronoise}
\end{align}
Thus the asymmetry contributes to both the drift and the noise.

We consider the joint regime
\begin{equation}
 N\longrightarrow\infty,\qquad T\longrightarrow\infty,\qquad
 \kappa\equiv\alpha N=\text{fixed}.
 \label{eq:jointregime}
\end{equation}
To construct a continuum description, let $u(X,\tau)$ denote the
coarse-grained particle density. We assume that the density varies slowly
on the lattice scale and replace the local pair occupation $n_i(n_i-1)$
by $u^2$. This replacement is exact for a Poisson distribution with mean
$u$, and we evaluate the pair moment in the local Poisson equilibrium of
the symmetric process. Expanding in spatial gradients gives the current $-u_X-\alpha u^2$
and current-noise variance $2u+\alpha u^2$. For a spreading pulse at
times of order $T$, $u\sim N/\sqrt{T}$, so the relative correction to the
noise is $\alpha u\sim\kappa/\sqrt{T}\ll1$. The lattice expansion also
produces $\alpha(u^2)_{XX}/2$, a correction to diffusion of the same
small relative order. In contrast, the ratio of nonlinear advection
to diffusion is $\alpha u\sqrt{T}\sim\kappa$ and remains finite.
Note that the occupation of
individual sites need not be large: a coarse-graining interval of length
$\ell$ with $1\ll\ell\ll\sqrt T$ and $N\ell/\sqrt T\gg1$ exists whenever
both $N$ and $T$ are sufficiently large.

Retaining the leading drift and representing the coarse-grained current
fluctuations by Gaussian white noise yields the FHD in the form of the Langevin equation
\begin{equation}
 u_\tau=u_{XX}+\alpha(u^2)_X+
 \partial_X[\sqrt{2u}\,\xi_{\rm mic}(X,\tau)],
 \label{eq:dimensional}
\end{equation}
where $\xi_{\rm mic}$ has unit space--time white-noise covariance, and the subscripts $\tau$ and $X$ stand for the partial derivatives. 
The localized initial particle release, $u(X,0)=N\delta(X)$, is represented by a delta function on
macroscopic scales. We use Eq.~\eqref{eq:dimensional} as the
FHD approximation to the microscopic dynamics.

\subsection{Fully rescaled equation and observable}

Introduce rescalings
\begin{equation}
 x=\frac{X}{\sqrt{T}},\qquad t=\frac\tau T,\qquad
 \rho(x,t)=\frac{\sqrt{T}}{N} u(X,\tau).
 \label{eq:scales}
\end{equation}
All continuum variables used from now on are dimensionless. The total
mass and terminal time are both one, and Eq.~\eqref{eq:dimensional} becomes
\begin{equation}
 \partial_t\rho=\partial_x^2\rho+\kappa\partial_x(\rho^2)
 +\partial_x\!\left[\sqrt{\frac{2\rho}{N}}\,\xi(x,t)\right],
 \quad x\in\R,\quad 0<t<1,\quad\rho\geq0,
 \label{eq:spde}
\end{equation}
with
\begin{equation}
 \langle\xi(x,t)\xi(x',t')\rangle=\delta(x-x')\delta(t-t'),\qquad
 \rho(x,0)=\delta(x),\qquad
 J=\int_0^\infty\rho(x,1)\,\dd x\in[0,1].
 \label{eq:data}
\end{equation}
To remind the reader, $\kappa=\alpha N$. 
The noise amplitude is of order $N^{-1/2}$, and the nonlinear coupling
$\kappa$ is independent of the observation time. Consequently,  leading continuum
statistics depend on $N$ and $\kappa$, but not explicitly on
$T$. 

Define the dimensionless rate function $S(J;\kappa)$ and scaled cumulant generating
function $\mu(\lambda;\kappa)$ by
\begin{equation}
 \mathcal P(J)\asymp e^{-NS(J;\kappa)},\qquad
 \mu(\lambda;\kappa)=\lim_{N\to\infty}\frac1N
 \ln\left\langle e^{N\lambda J}\right\rangle,
 \quad \mu(0;\kappa)=0.
 \label{eq:cgfdef}
\end{equation}
We suppress the argument
$\kappa$ when no ambiguity arises. The limit $N\to \infty$ refers to the joint limit~\eqref{eq:jointregime} at fixed $\kappa$.
The rate function and cumulant generating function obtained
below are related by the Legendre transform:
\begin{equation}
 \mu'(\lambda)=J,\qquad S'(J)=\lambda,\qquad
 S(J)=\lambda J-\mu(\lambda).
 \label{eq:legendre}
\end{equation}

\section{Macroscopic fluctuation theory}\label{sec:mft}

From the continuity equation $\rho_t+j_x=0$, we identify the deterministic current as
$-\rho_x-\kappa\rho^2$. The MFT action, that is, the cost of a density and current history~\cite{MFT}, is
\begin{equation}
 \mathcal I[\rho,j]=\frac14\int_0^1\!\dd t\int_\R\!\dd x\,
 \frac{(j+\rho_x+\kappa\rho^2)^2}{\rho}.
 \label{eq:cost}
\end{equation}
As usual in MFT, we assume that local equilibrium holds along the optimal
histories, not only along typical ones, so that the local pair occupation
entering the asymmetric current is $u^2$ also in atypical histories.
The Hamiltonian and optimal current are
\begin{equation}
 \mathcal H=\int_\R(-\rho_xp_x-\kappa\rho^2p_x+\rho p_x^2)\,\dd x,
 \qquad j=-\rho_x-\kappa\rho^2+2\rho p_x.
 \label{eq:ham}
\end{equation}
The ensuing Hamilton's equations for the optimal density $\rho(x,t)$ and the conjugate field $p(x,t)$, 
\begin{align}
 \rho_t&=\rho_{xx}+\kappa(\rho^2)_x-2(\rho p_x)_x,\label{eq:mft1}\\
 p_t&=-p_{xx}+2\kappa\rho p_x-p_x^2,\label{eq:mft2}
\end{align}
should be solved with the initial condition $\rho(x,0)=\delta(x)$ and the terminal condition $p(x,1)=\lambda\Theta(x)$ \cite{DG2}, where $\Theta(x)$ is the Heaviside step function. 
Here $\lambda$ plays a double role. It is the Lagrange multiplier
that enforces the constraint $\int_0^\infty\rho(x,1)\,\dd x=J$, and, by
Eq.~\eqref{eq:legendre}, it is the parameter conjugate to $J$ in the
cumulant generating function $\mu(\lambda)$.

Introduce the
auxiliary Levi fields
\begin{equation}
 a=\kappa\rho,\qquad b=-p_x.
\end{equation}
These fields obey the integrable Levi system
\begin{align}
 a_t&=a_{xx}+(a^2+2ab)_x,\label{eq:levi1}\\
 b_t&=-b_{xx}+(b^2+2ab)_x;\label{eq:levi2}
\end{align}
see the unnumbered equations immediately before Eq. (44) in Ref. \cite{Levi}. They are also related, through a differential change of fields,  to the Kaup–Boussinesq equations describing bidirectional long waves in shallow water \cite{Broer,Kaup}.

Equations (\ref{eq:levi1}) and (\ref{eq:levi2}) should be solved with 
\begin{equation}
 a(x,0)=\kappa\delta(x),\quad b(x,1)=-\lambda\delta(x),\quad
 \int_\R b\,\dd x=-\lambda.
 \label{eq:levibc}
\end{equation}
The action evaluated along an optimal history is
\begin{equation}
 \mathcal I=\int_0^1\dd t\int_\R\dd x\,\rho p_x^2
 =\frac1\kappa\int_0^1\dd t\int_\R\dd x\,ab^2.
 \label{actiondirect}
\end{equation}
To leading order in $N$, it gives the rate function, $S(J)=\mathcal I$,
which we will also call the action.

\section{Inverse-scattering solution}\label{sec:ism}
\subsection{Lax pair and gauge reduction to AKNS}

The ISM associates the nonlinear evolution equations with an
auxiliary linear problem, called a Lax pair. Its compatibility
condition reproduces the nonlinear equations. The auxiliary
problem depends on a complex spectral parameter $z$, which
plays a role analogous to the wave number in a Fourier
transform \cite{AblowitzSegur}. Let $s=(a+b)/2$. A Lax pair for the Levi system is known~\cite{Levi,Encyclopedia}.
Written in our notation, it is
\begin{equation}
 \Psi_x=\mathsf L\Psi,\qquad \Psi_t=\mathsf V\Psi,
\end{equation}
\begin{equation}
 \mathsf L=\begin{pmatrix}s-z&-b\\a&z-s\end{pmatrix},\qquad
 \mathsf V=2(z+s)\mathsf L+
 \partial_x\begin{pmatrix}(a-b)/2&b\\a&(b-a)/2\end{pmatrix}.
 \label{eq:lax}
\end{equation}
Direct substitution shows that $\mathsf L_t-\mathsf V_x+
[\mathsf L,\mathsf V]=0$ is equivalent to Eqs.~\eqref{eq:levi1} and \eqref{eq:levi2}. 

Let us define
\begin{equation}
 F(x,t)=\int_{-\infty}^x(a+b)(y,t)\,\dd y,\qquad
 Q=ae^F,\qquad R=-be^{-F}.
 \label{eq:gaugefields}
\end{equation}
Equations~\eqref{eq:levi1} and \eqref{eq:levi2} are conservation laws.
The quantities differentiated on their right-hand sides,
$a_x+a^2+2ab=-\kappa j$ and $-b_x+b^2+2ab=-p_t$ [see Eq.~\eqref{eq:mft2}],
vanish as $x\to-\infty$. Integrating these equations from $-\infty$
to $x$, we obtain
\begin{equation}
 F_x=a+b,\qquad F_t=a_x-b_x+a^2+b^2+4ab.
\end{equation}
Writing $\Psi=\operatorname{diag}(e^{F/2},e^{-F/2})\Phi$ gives
\begin{align}
 \Phi_x&=\begin{pmatrix}-z&R\\Q&z\end{pmatrix}\Phi,\label{eq:aknsx}\\
 \Phi_t&=\begin{pmatrix}-2z^2+QR&2zR-R_x\\
                         2zQ+Q_x&2z^2-QR\end{pmatrix}\Phi.
 \label{eq:aknst}
\end{align}
Their compatibility condition is the real AKNS system~\cite{AKNS}
\begin{equation}
 Q_t=Q_{xx}-2Q^2R,\qquad R_t=-R_{xx}+2QR^2.
 \label{eq:akns}
\end{equation}
Equations~\eqref{eq:aknsx} and \eqref{eq:aknst} thus constitute the
standard AKNS scattering problem, to which the ISM applies.

\subsection{The strengths of the transformed deltas}

For finite $\lambda$, the fields $b(x,0)$ and $a(x,1)$ remain bounded near
$x=0$. Writing $a=F_x-b$, we have $Q=ae^F=(e^F)_x-be^F$. Since $b(x,0)$
is bounded, the delta-function part of $Q(x,0)$ comes only from the jump
of $e^F$ at $x=0$. The function $F$ jumps there by $\kappa$, and
$F(0-,0)=\int_{-\infty}^0b(x,0)\,\dd x$. Hence
\begin{equation}
 Q(x,0)=c\delta(x),\quad\text{where}\quad c=(e^\kappa-1)e^{\int_{-\infty}^0b(x,0)\,\dd x}.
 \label{eq:c}
\end{equation}
Similarly, $R=-be^{-F}=(e^{-F})_x+ae^{-F}$, and $a(x,1)$ is bounded near
$x=0$. Since $F(0-,1)=\kappa(1-J)$ and $F$ jumps by $-\lambda$ at $x=0$, we
obtain
\begin{equation}
 R(x,1)=d\delta(x),\quad \text{where} \quad d=(e^\lambda-1)e^{\kappa(J-1)}.
 \label{eq:d}
\end{equation}
Away from the origin, $Q(x,0)=0$ and $R(x,1)=0$, so Eqs.~\eqref{eq:c}
and \eqref{eq:d} give these fields in full.
The fields $R(x,0)$ and $Q(x,1)$ are bounded near $x=0$, so the jumps in
the auxiliary solutions across $x=0$ at $t=0$ and $t=1$ are determined
solely by the delta-function strengths $c$ and $d$, respectively.

\subsection{Transfer matrices}

Where the fields $Q$ and $R$ vanish, the spatial auxiliary
equations have solutions proportional to $e^{-zx}$ and
$e^{zx}$. We set $z=ik/2$ with real $k$, so that both solutions
are bounded and can be normalized at $x=\pm\infty$. At fixed time, we
factor out these known spatial dependences,
$\operatorname{diag}(e^{-ikx/2},e^{ikx/2})$, and define the
transfer matrix $\mathsf U(k,t)$ to map the remaining
amplitudes from $x=-\infty$ to $x=+\infty$.
At $t=0$ only $R$ is nonzero on either side of $x=0$, and at $t=1$
only $Q$. The transfer across each half-line is then triangular, with
the off-diagonal entry given by the one-sided transforms
\begin{equation}
 r_\pm(k)=\int_{\R_\pm}R(x,0)e^{ikx}\,\dd x,\qquad
 q_\pm(k)=\int_{\R_\pm}Q(x,1)e^{-ikx}\,\dd x.
 \label{eq:halffourier}
\end{equation}
The triangular transfers on either side of each delta give
\begin{align}
 \mathsf U(k,0)&=
 \begin{pmatrix}1&r_+\\0&1\end{pmatrix}
 \begin{pmatrix}1&0\\c&1\end{pmatrix}
 \begin{pmatrix}1&r_-\\0&1\end{pmatrix},\label{eq:S0}\\
 \mathsf U(k,1)&=
 \begin{pmatrix}1&0\\q_+&1\end{pmatrix}
 \begin{pmatrix}1&d\\0&1\end{pmatrix}
 \begin{pmatrix}1&0\\q_-&1\end{pmatrix}.\label{eq:ST}
\end{align}
The time part \eqref{eq:aknst} implies
\begin{equation}
 U_{11,t}=U_{22,t}=0,\quad U_{12,t}=k^2 U_{12},\quad
 U_{21,t}=-k^2 U_{21}.
\end{equation}
Consequently
\begin{equation}
 A_+=1+cr_+=1+dq_-,\qquad A_-=1+cr_-=1+dq_+,
 \label{eq:Afactors}
\end{equation}
and $\det\mathsf U=1$ yields
\begin{equation}
 A_+(k)A_-(k)=1+cd\,e^{-k^2}\equiv f(k).
 \label{eq:factorization}
\end{equation}
To solve the factorization problem~\eqref{eq:factorization}, we now continue $k$ into
the complex plane. The one-sided transforms imply that $A_+$
is analytic in the upper half-plane and $A_-$ in the lower
half-plane, with both tending to one at infinity in their domains.

We now assume that $A_+$ and $A_-$ have no zeros in their respective
analyticity half-planes. In scattering-theory terms, the auxiliary
problem then has no discrete spectrum~\cite{AblowitzSegur}, and the
factorization is fixed by the continuous spectrum alone. We return to the consistency of this
assumption at the end of the next subsection. Taking logarithms turns $A_+A_-=f$ into an additive
decomposition. The parts analytic in the upper and lower half-planes are obtained by Cauchy-type integrals (Sokhotski–Plemelj formulas):
\begin{equation}
 \ln A_\pm(k)=\pm\frac{1}{2\pi i}
 \int_{-\infty}^{\infty}\frac{\ln f(\ell)}{\ell-k}\,\dd\ell,
 \qquad \pm\operatorname{Im}k>0.
 \label{eq:WH}
\end{equation}
Here $\ln f$ is the real logarithm, since $f(\ell)>0$ for real $\ell$, as
verified in Sec.~\ref{sec:transferredmass}, and $\ln A_\pm\to0$ as
$|k|\to\infty$.
Because $f$ is even, its principal-value contribution at $k=0$ vanishes.
Thus the real-axis boundary values satisfy
\begin{equation}
 A_+(0)=A_-(0)=\sqrt{1+cd}.
 \label{eq:zero}
\end{equation}

\subsection{The transferred mass}\label{sec:transferredmass}

At $t=1$, $b=-\lambda\delta(x)$, so for $x\neq0$ we have $F_x=a$ and
$Q=(e^F)_x$. Setting $k=0$ in Eq.~\eqref{eq:halffourier} and using
$F(0-,1)=\kappa(1-J)$, $F(0+,1)=\kappa(1-J)-\lambda$, and
$F(+\infty,1)=\kappa-\lambda$, we obtain
\begin{equation}
 q_-(0)=e^{\kappa(1-J)}-1,\qquad
 q_+(0)=e^{\kappa-\lambda}-e^{\kappa(1-J)-\lambda}.
\end{equation}
For $\lambda\ne0$, Eqs.~\eqref{eq:Afactors} and \eqref{eq:zero} imply
$q_-(0)=q_+(0)$, hence
\begin{equation}
 J(\lambda)=\frac1\kappa\ln\frac{1+e^\lambda}{1+e^{\lambda-\kappa}}.
 \label{eq:Jlambda}
\end{equation}
The mean transferred fraction,
\begin{equation}
 \bar{J}=\frac1\kappa\ln\frac{2}{1+e^{-\kappa}},
 \label{eq:Jbar}
\end{equation}
follows from Eq.~\eqref{eq:Jlambda} by continuity at $\lambda=0$. The initial factors also
give $A_-(0)=e^\kappa-c$ and $A_+(0)=e^{-\kappa}+ce^{\lambda-\kappa}$.
Solving for the endpoint strengths gives
\begin{equation}
 c=\frac{e^{2\kappa}-1}{e^\kappa+e^\lambda},\qquad
 d=\frac{e^{2\lambda}-1}{e^\kappa+e^\lambda},\qquad
 \sqrt{1+cd}=\frac{1+e^{\kappa+\lambda}}{e^\kappa+e^\lambda}.
 \label{eq:cdexplicit}
\end{equation}
For every finite real $\lambda$ and $\kappa>0$, Eq.~\eqref{eq:cdexplicit}
gives $cd>-1$, so $f(k)>0$ for real $k$ and the Cauchy-type integrals~\eqref{eq:WH}
are well defined. Their exponentials provide zero-free scattering
factors, continuously connected to $A_\pm=1$ at $\lambda=0$, where
$R\equiv0$. This establishes the consistency of the zero-free solution,
but, strictly speaking, does not exclude other solutions of the MFT
equations, with discrete spectrum, which could compete with the one we
found. However, the direct numerical solutions of
Sec.~\ref{sec:numerics}, which make no use of the scattering analysis,
agree with the zero-free solution over the whole range $|\lambda|\leq6$
that we explored, thus strongly supporting it.

With $c$ and $d$ known, the scattering data are complete. In principle,
they determine the full optimal history through the standard inverse
problem for the AKNS system~\cite{AblowitzSegur}. We do not solve it
here, as it is not needed for the mass-transfer statistics.

\section{Mass-transfer statistics}\label{sec:statistics}
\subsection{Generating function and rate function}

Integrating Eq.~\eqref{eq:Jlambda} over $\lambda$ [see
Eq.~\eqref{eq:legendre}] and imposing $\mu(0)=0$, we arrive at the exact cumulant generating function of the
transferred mass fraction we are after:
\begin{equation} \label{eq:mu}
\mu(\lambda)=\frac1\kappa\left[-\Li_2(-e^\lambda)+\Li_2(-e^{\lambda-\kappa})
 +\Li_2(-1)-\Li_2(-e^{-\kappa})\right].
\end{equation}
Here $\Li_2(\dots)$ is the dilogarithm~\cite{DLMF},
\begin{equation}
 \Li_2(w)=-\int_0^w\frac{\ln(1-v)}{v}\,\dd v
 =\sum_{n=1}^\infty\frac{w^n}{n^2}\quad(|w|\leq1),
\end{equation}
with $\Li_2(-1)=-\pi^2/12$. Its branch cut runs along $[1,\infty)$, so
all dilogarithms in Eq.~\eqref{eq:mu} are real, since their arguments
are negative. Equivalently,
\begin{equation}
 \mu(\lambda)=\frac1\kappa\int_0^\kappa
 \ln\frac{1+e^{\lambda-y}}{1+e^{-y}}\,\dd y.
 \label{eq:muintegral}
\end{equation}
The latter representation is useful for numerical evaluation and shows strict
convexity for finite $\lambda$:
\begin{equation}
 \mu''(\lambda)=\frac1\kappa\left(
 \frac{e^\lambda}{1+e^\lambda}
 -\frac{e^{\lambda-\kappa}}{1+e^{\lambda-\kappa}}\right)>0.
\end{equation}
For $0<J<1$, inversion gives the rate function:
\begin{equation}
 \lambda(J)=\ln\frac{e^{\kappa J}-1}{1-e^{-\kappa(1-J)}},\qquad
 S(J)=J\lambda(J)-\mu[\lambda(J)].
 \label{eq:rate}
\end{equation}

\subsection{Reflection symmetry}\label{sec:reflection}

Equation~\eqref{eq:Jlambda} also yields the following symmetry
relations, the second of which follows from the first via
Eq.~\eqref{eq:legendre}:
\begin{equation}
 J(\kappa-\lambda)=1-J(\lambda),\qquad
 S(1-J)-S(J)=\kappa\left(\frac12-J\right).
 \label{eq:reflection}
\end{equation}
These relations connect complementary transferred fractions.
The conjugate parameters $\lambda$ and $\kappa-\lambda$ select
$J$ and $1-J$, respectively, while the difference between
their actions quantifies the preference for leftward
transfer induced by the microscopic asymmetry. In terms of the centered
transferred fraction $\eta=J-1/2$, the second relation reads
$\mathcal P(\eta)/\mathcal P(-\eta)\asymp e^{-N\kappa \eta}$. This has the algebraic
form of a Gallavotti--Cohen fluctuation relation~\cite{GC1995,Kurchan1998,LS1999}, although we do not
identify $N\kappa \eta$ with an entropy production. As in the annealed step-initial-condition problem studied by Derrida and
Gerschenfeld~\cite{DG2}, the rate-function symmetry holds here for a
transient evolution that starts far from a stationary state.

\subsection{Typical fluctuations and limiting cases}

Expanding $\mu(\lambda)$ to second order in $\lambda$, we obtain the
leading variance of $J$ and the Gaussian approximation of its
distribution around the mean~\eqref{eq:Jbar}:
\begin{align}
 \operatorname{Var}J&=\frac{1}{2N\kappa}
 \tanh\frac\kappa2+o(N^{-1}),\label{eq:variance}\\
 S_{\rm G}(J)&=\frac{\kappa}{\tanh(\kappa/2)}(J-\bar{J})^2,
 \qquad J\to \bar{J}.\label{eq:gaussian}
\end{align}
In Appendix~\ref{app:checks}, we independently verify the mean
and variance using the deterministic Burgers equation and
the linearized FHD equation~(\ref{eq:spde}), respectively.

In the zero-asymmetry limit, we recover the familiar
binomial statistics of independent random walkers.
In the continuum limit, each of the $N$ walkers released at the origin is located
to the right of the origin with probability $1/2$.
The transferred particle number is therefore binomial.
The corresponding cumulant generating function and rate
function are reproduced by the $\kappa\to0$ limit of the
ISM solution at fixed $\lambda$ and fixed $J\in(0,1)$,
respectively:
\begin{equation}
 \mu(\lambda)\longrightarrow\ln\frac{1+e^\lambda}{2},\qquad
 S(J)\longrightarrow J\ln(2J)+(1-J)\ln[2(1-J)].
\end{equation}
Indeed, as $\kappa\to0$, the normalized integral in
Eq.~\eqref{eq:muintegral} tends to its integrand evaluated at $y=0$,
giving the first limit, while
Eq.~\eqref{eq:rate} gives $\lambda(J)\to\ln[J/(1-J)]$, which leads to
the second. This rate function vanishes at $J=1/2$ and behaves as
$2(J-1/2)^2$ near it, in agreement with the $\kappa\to0$ limits of
Eqs.~\eqref{eq:variance} and \eqref{eq:gaussian}, where
$\bar{J}\to1/2$ and $N\operatorname{Var}J\to1/4$.

\subsection{Endpoint asymptotics}

As expected on  physical grounds, the action $S(J)$ remains finite at both endpoints:
\begin{equation}
 S(0)=\frac{\pi^2/12+\Li_2(-e^{-\kappa})}{\kappa},\qquad
 S(1)=S(0)+\frac\kappa2.
 \label{eq:endvalues}
\end{equation}
This is in contrast to the WAKMP model where $S(0)$ and $S(1)$ are infinite \cite{WAKMP}.
For fixed $\kappa>0$, expansion
of the exact inverse relation \eqref{eq:rate} at $J=0$ gives
\begin{equation}
 \lambda(J)=\ln\frac{\kappa J}{1-e^{-\kappa}}
 +\frac\kappa2\coth\frac\kappa2\,J+O(J^2).
 \label{eq:lambdaendpoint}
\end{equation}
Integrating the Legendre relation $S'(J)=\lambda(J)$ yields
\begin{equation}
 S(J)=S(0)+J\left(\ln\frac{\kappa J}{1-e^{-\kappa}}-1\right)
 +\frac\kappa4\coth\frac\kappa2\,J^2+O(J^3),\qquad J\to0.
 \label{eq:leftendpoint}
\end{equation}
Putting $\delta=1-J$ and using Eq.~\eqref{eq:reflection} gives the other endpoint:
\begin{equation}\label{eq:rightendpoint}
S(1-\delta)=S(1)+\delta\left(
 \ln\frac{\kappa\delta}{e^\kappa-1}-1\right)
 +\frac\kappa4\coth\frac\kappa2\,\delta^2+O(\delta^3),
 \qquad \delta\to0.
\end{equation}
The universal leading nonanalytic corrections are $J\ln J$ and
$(1-J)\ln(1-J)$.  In particular, $S'(0+)=-\infty$ and
$S'(1-)=+\infty$, although both actions are finite. The expansions are for
fixed coupling; when $\kappa$ is large their use also requires
$\kappa J\ll1$ or $\kappa(1-J)\ll1$, respectively.

At $\kappa=0$, both expansions reduce continuously to
$\ln2+\zeta(\ln\zeta-1)+\zeta^2/2+O(\zeta^3)$, with $\zeta=J$ or
$\zeta=\delta$.
Here the endpoint values are limits of the continuum rate function as
$J\to0$ or $J\to1$, taken after the weak-noise limit. Resolving individual
particle counts when $NJ$ or $N(1-J)$ is of order one requires returning to the discrete
microscopic description.

\begin{figure}[tbp]
 \centering
 \includegraphics[width=0.50\textwidth]{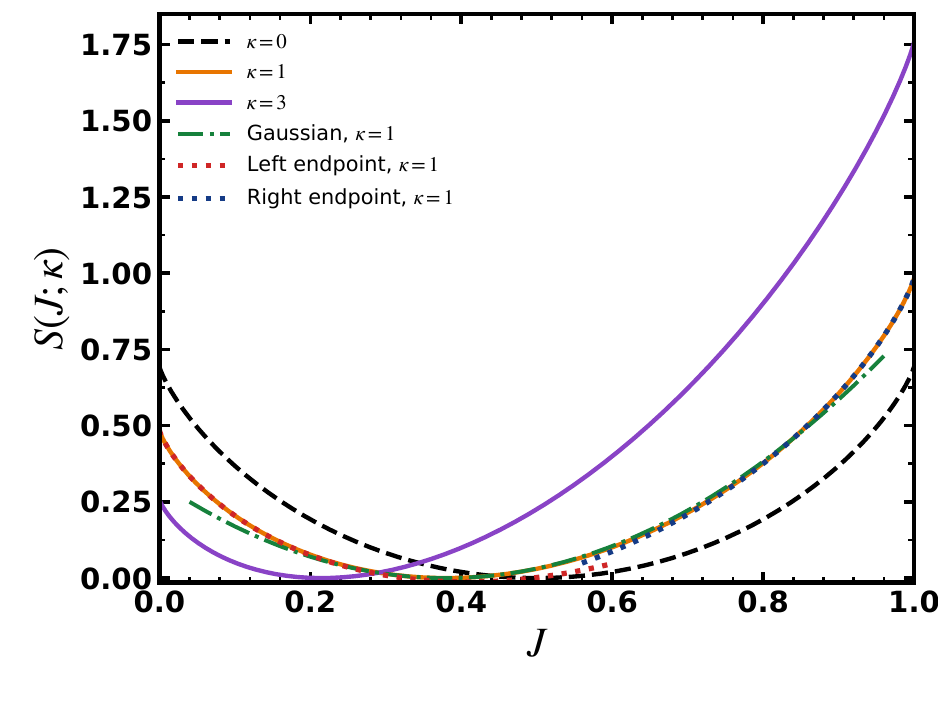}
 \caption{Dimensionless action for $\kappa=0,1,3$ (black dashed, orange solid, and purple solid curves,
 respectively), evaluated
 from Eqs.~\eqref{eq:muintegral} and \eqref{eq:rate}, with the continuous
 $\kappa\to0$ limit used for the symmetric case. The green dash-dotted curve
 is the Gaussian approximation \eqref{eq:gaussian} for $\kappa=1$. 
 The red and dark-blue dotted curves are the left and right endpoint expansions
 \eqref{eq:leftendpoint} and \eqref{eq:rightendpoint} for $\kappa=1$,
 including their quadratic terms. The minima of the exact action occur at $\bar{J}\simeq0.5000,0.3799,0.2149$, as described by Eq.~(\ref{eq:Jbar}), for the three increasing
 values of $\kappa$.}
 \label{fig:action}
\end{figure}

Figure~\ref{fig:action} illustrates the effect of asymmetry on the
mass-transfer statistics. Increasing $\kappa$ shifts the minimum toward
smaller $J$, lowers the cost of nearly vanishing transfer to the right,
and increases the cost of transferring nearly all the mass to the right.
For the particular value $\kappa=1$, we also show the Gaussian approximation and the two endpoint
expansions.

\subsection{Poisson-binomial form}\label{sec:poissonbinomial}

The exact equation~\eqref{eq:muintegral} admits a simple probabilistic interpretation.
Since
\begin{equation}
 \frac{1+e^{\lambda-y}}{1+e^{-y}}=1-\omega(y)+\omega(y)\,e^\lambda,\quad \text{where}\quad
 \omega(y)=\frac{1}{1+e^{y}},
\end{equation}
Eq.~\eqref{eq:muintegral} can be rewritten as
\begin{equation}
 \mu(\lambda)=\frac1\kappa\int_0^\kappa
 \ln\left[1-\omega(y)+\omega(y)\,e^\lambda\right]\dd y.
 \label{eq:poissonbinomial}
\end{equation}
This is the scaled cumulant generating function of a sum of independent
Bernoulli variables. Indeed, let $X_1,\dots,X_N$ be independent, with
$X_j=1$ with probability $\omega_j=\omega(\kappa j/N)$ and $X_j=0$
otherwise. Then
\begin{equation}
 \frac1N\ln\left\langle e^{\lambda\sum_jX_j}\right\rangle
 =\frac1N\sum_{j=1}^N\ln\left(1-\omega_j+\omega_j e^\lambda\right)
 \longrightarrow
 \frac1\kappa\int_0^\kappa\ln\left[1-\omega(y)+\omega(y)\,e^\lambda\right]\dd y
\end{equation}
as $N\to\infty$, which is Eq.~\eqref{eq:poissonbinomial}.
Thus, to leading order in $N$, the transferred fraction has the
large-deviation statistics of a Poisson-binomial distribution, that is,
of the number of successes in independent trials with different success
probabilities. Here the success probabilities are $\omega(y_j)$, where
the fixed values $y_j=\kappa j/N$ uniformly sample $[0,\kappa]$.
The limiting distribution of the success probabilities is unique:
$e^{-\lambda}\mu'(\lambda)$, regarded as a function of $e^\lambda$, is the
Stieltjes transform of the limiting distribution of $e^{y_j}$.

Several results derived above
follow immediately. The mean~\eqref{eq:Jbar} is
$\bar{J}=\kappa^{-1}\int_0^\kappa \omega(y)\,\dd y$. In the auxiliary
Bernoulli model, all trials fail with probability $\prod_j(1-\omega_j)$,
and all succeed with probability $\prod_j \omega_j$, so that
\begin{equation}
 S(0)=-\frac1\kappa\int_0^\kappa\ln[1-\omega(y)]\,\dd y,\qquad
 S(1)=-\frac1\kappa\int_0^\kappa\ln \omega(y)\,\dd y,
\end{equation}
in agreement with Eq.~\eqref{eq:endvalues}. Since
$\ln\{[1-\omega(y)]/\omega(y)\}=y$, their difference is $\kappa/2$. For $\kappa=0$
all probabilities equal $1/2$, and the binomial statistics of independent
walkers are recovered.

We emphasize that Eq.~\eqref{eq:poissonbinomial} is a statement about
the large-deviation function only. It does not imply that the particles
actually move independently, and we have no derivation of the
probabilities $\omega(y)$ that bypasses the ISM solution.

\subsection{Duality}\label{sec:duality}

Besides the reflection symmetry~\eqref{eq:reflection}, which relates
$\lambda$ and $\kappa-\lambda$ at fixed $\kappa$, the cumulant
generating function~\eqref{eq:mu} obeys a different and less obvious
symmetry, which exchanges the roles of $\kappa$ and $\lambda$. To
exhibit it, we note that Eq.~\eqref{eq:Jlambda} gives
$\partial_\kappa\partial_\lambda(\kappa\mu)=1/(1+e^{\kappa-\lambda})$, and
$\kappa\mu$ vanishes at $\kappa=0$ and at $\lambda=0$. Therefore
\begin{equation}
 \kappa\,\mu(\lambda;\kappa)
 =\int_0^\kappa\dd y\int_0^\lambda\dd\theta\,\frac{1}{1+e^{y-\theta}},
 \label{eq:doubleintegral}
\end{equation}
and the integration over $\theta$ yields Eq.~\eqref{eq:poissonbinomial}. Since
$1/(1+e^{y-\theta})+1/(1+e^{\theta-y})=1$, Eq.~\eqref{eq:doubleintegral} implies
\begin{equation}
 \kappa\,\mu(\lambda;\kappa)+\lambda\,\mu(\kappa;\lambda)=\kappa\lambda.
 \label{eq:dualityidentity}
\end{equation}
The asymmetry parameter $\kappa$ and the conjugate parameter $\lambda$ thus
enter on an equal footing. This identity reflects a symmetry of the MFT problem itself. In terms of
$Z=e^{\kappa h}$, where $h(x,t)=\int_{-\infty}^x\rho(y,t)\,\dd y$, and
$\varphi=e^p$, with $p(-\infty,t)=0$, Eq.~\eqref{eq:mft1}, integrated
from $-\infty$ to $x$, and Eq.~\eqref{eq:mft2} become
\begin{equation}
 Z_t=Z_{xx}-2\frac{\varphi_x}{\varphi}Z_x,\qquad
 \varphi_t=-\varphi_{xx}+2\frac{Z_x}{Z}\varphi_x.
 \label{eq:Zphi}
\end{equation}
The boundary conditions are $Z(x,0)=1+(e^\kappa-1)\Theta(x)$ and
$\varphi(x,1)=1+(e^\lambda-1)\Theta(x)$. This boundary-value problem
is invariant under $Z(x,t)\leftrightarrow\varphi(x,1-t)$
combined with $\kappa\leftrightarrow\lambda$. For $\lambda<0$, the
exchanged problem has negative coupling, which describes the spatially
reflected, right-biased model.

\subsection{Numerical verification}\label{sec:numerics}

We solved Eqs.~\eqref{eq:mft1} and \eqref{eq:mft2} numerically by a damped
Chernykh--Stepanov forward--backward iteration algorithm~\cite{CS2001} in the canonical Hopf--Cole
variables $\varphi=e^p$ and $\chi=\rho e^{-p}$. At each iteration,
$\varphi$ is evolved backward from its prescribed terminal step, and
$\chi$ forward from $\chi(x,0)=\rho(x,0)/\varphi(x,0)$.
We used an implicit midpoint time discretization with time nodes clustered
near $t=0,1$, spatial finite differences derived from a discretized
Hamiltonian, and mixing of successive iterates. The action was evaluated directly from the first relation in
Eq.~(\ref{actiondirect}). We monitored conservation
of the mass, momentum, unconstrained Hamiltonian, and a higher
integral of motion, see Appendix~\ref{app:conservation}.

Figure~\ref{fig:profiles} shows, at three moments of time, optimal density profiles for $\lambda=-6,0$ and $6$. The zero-bias history $\lambda=0$ corresponds to the
deterministic evolution, whereas negative and positive biases respectively
suppress and enhance the mass transferred to the right. 

\begin{figure}[tbp]
 \centering
 \includegraphics[width=0.95\textwidth]{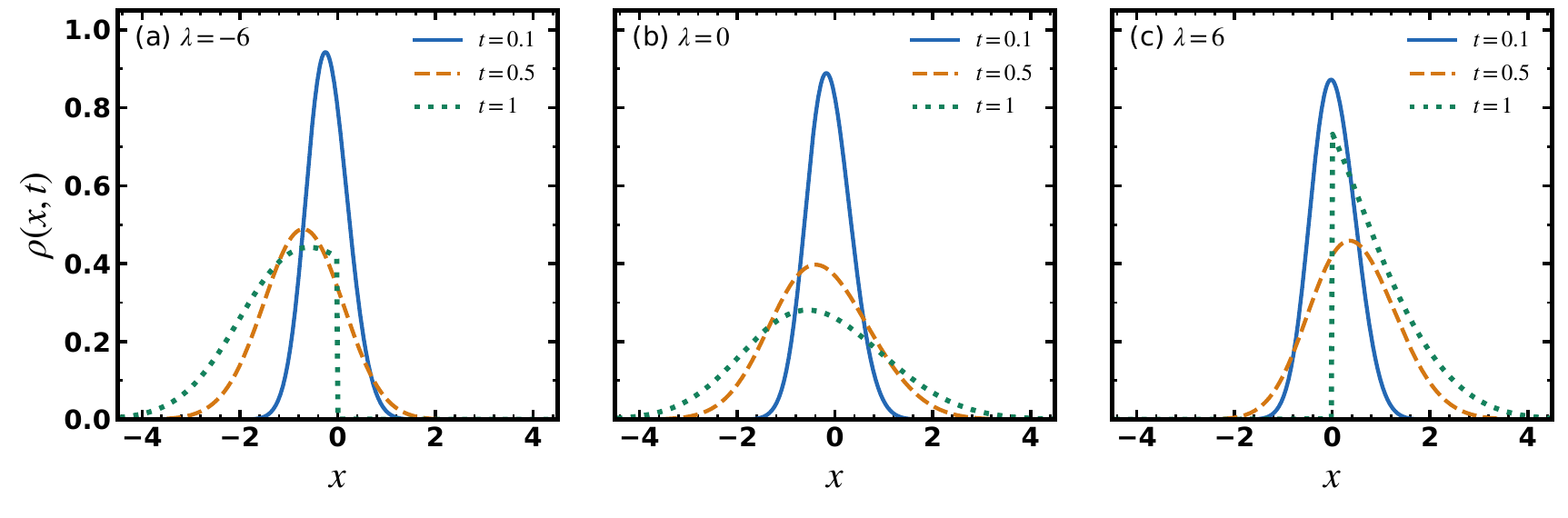}
 \caption{Numerically found optimal density profiles at
 $\kappa=1$: (a) $\lambda=-6$, (b) $\lambda=0$ (deterministic evolution),
 and (c) $\lambda=6$. Blue solid, orange dashed, and green dotted curves
 correspond to $t=0.1$, $0.5$, and $1$, respectively. The profiles are
 obtained on the finest spatial mesh, $\Delta x=0.0125$, with 4000 time intervals.}
 \label{fig:profiles}
\end{figure}

\begin{figure}[tbp]
 \centering
 \includegraphics[width=0.45\textwidth]{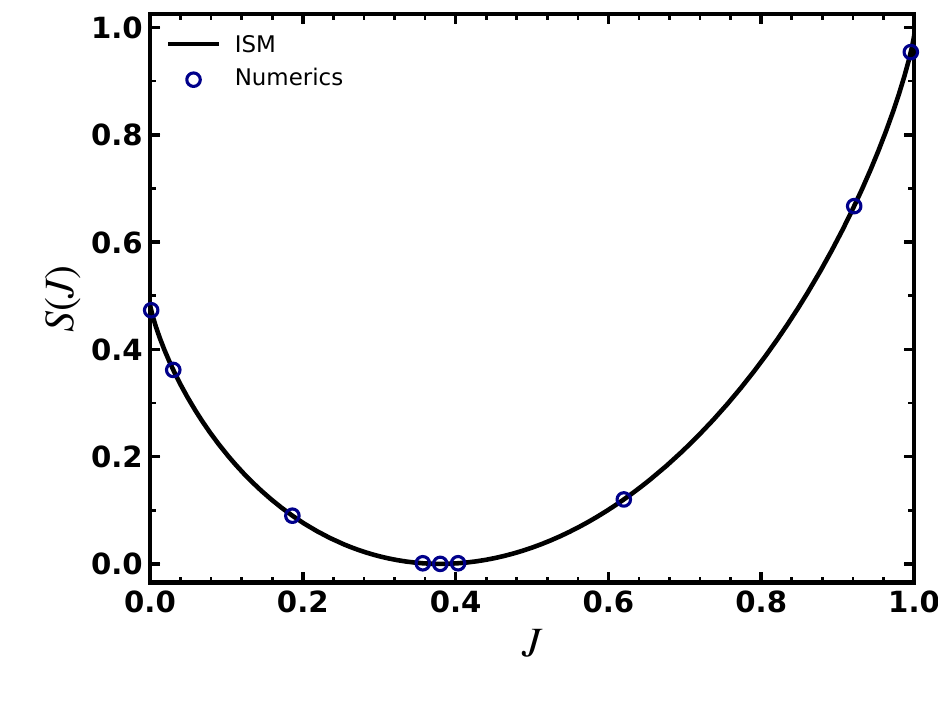}
 \caption{Action versus transferred mass at $\kappa=1$: ISM prediction (solid line) and numerical MFT results (circles),
 for $\lambda=0,\pm0.1,\pm1,\pm3,\pm6$. Both coordinates of each circle
 are extrapolated to zero mesh spacing as described in the text.}
 \label{fig:numerics}
\end{figure}

Figure~\ref{fig:numerics} compares the ISM results for the action vs. $J$ with those found numerically for
$\kappa=1$. The numerical points use Richardson extrapolation
$F_{\rm ext}=2F(\Delta x/2)-F(\Delta x)$ for both $F=J$ and $F=S$, with spatial meshes
$\Delta x=0.025$ and $\Delta x/2=0.0125$ on $[-10,10]$ and respectively 2000 and 4000
time intervals. At the boundaries of the numerical domain, we imposed
$\chi=0$, with $\varphi=1$ on the left and $\varphi=e^\lambda$ on the right.
The extrapolation removes the observed leading first-order mesh error
associated with the singular endpoint data. The largest absolute
discrepancies are $5.2\times10^{-6}$ in $J$ and $6.8\times10^{-5}$ in $S$.
The agreement strongly supports the analytical solution, including
the assumption, made in Sec.~\ref{sec:ism}, that the scattering factors
are zero-free.

\section{Discussion}\label{sec:discussion}

Assuming weak transport asymmetry, $\alpha=\kappa/N$, and working
at long times $T\gg1$, we obtained an FHD description
of the asymmetric zero-range process in terms of a stochastic Burgers
equation with a conservative square-root-density white noise. The ensuing
MFT equations, which describe the optimal path of extreme mass transfer,
coincide with the Levi system~\cite{Levi}. As we have shown, with the
initial and terminal conditions intrinsic to the mass transfer following
a localized release of particles, these MFT equations are exactly
solvable by the ISM. The main result is the exact cumulant generating
function~\eqref{eq:mu}, expressed through dilogarithms, which yields the
explicit rate function~\eqref{eq:rate}. The reflection
relation~\eqref{eq:reflection} quantifies the left-right asymmetry of
the large deviations and has the algebraic form of a Gallavotti--Cohen
fluctuation relation. The mean~\eqref{eq:Jbar} and
variance~\eqref{eq:variance} agree with independent analytical
calculations (Appendix~\ref{app:checks}), and the $\kappa\to0$ limit
recovers the binomial statistics of independent walkers. As expected on
physical grounds, both endpoint actions are finite, whereas the endpoint
slopes of $S(J)$ diverge logarithmically. The cumulant generating
function has a Poisson-binomial form and obeys an exact
duality~\eqref{eq:dualityidentity}, in which the asymmetry parameter
$\kappa$ and the conjugate parameter $\lambda$ enter on an equal
footing; the duality reflects a symmetry of the MFT boundary-value
problem under the exchange of the initial and terminal data. Finally,
the agreement with numerical MFT solutions in Sec.~\ref{sec:numerics},
which make no use of the scattering analysis, strongly supports the
assumption that the scattering factors are zero-free and indicates that
the resulting solution is the relevant optimal history: at least throughout the
explored range $|\lambda|\leq6$. Importantly, the cumulant generating function we have found is
analytic and strictly convex for all real $\lambda$, showing no sign of a
dynamical phase transition.

Several directions for further work suggest themselves. The first
concerns the structure of the result. As shown in
Sec.~\ref{sec:poissonbinomial}, the cumulant generating function
coincides with that of a Poisson-binomial distribution: to leading
order, the transferred fraction has the large-deviation statistics of
$N$ independent Bernoulli trials with success probabilities
$\omega(y_j)=1/(1+e^{y_j})$, where the fixed values $y_j=\kappa j/N$ uniformly sample
$[0,\kappa]$. This
form yields the endpoint actions and the independent-walker limit at
once, but we have obtained it only a posteriori, from the ISM solution.
Its simplicity suggests an underlying structure.

Second, it would be interesting to identify other exactly solvable
settings for the same model. The bulk MFT equations are the Levi system
for any initial condition. What made the present problem tractable is
the combination of the delta-function initial density and the step-like
terminal condition, which reduced the scattering problem to a scalar
factorization. A natural candidate is an annealed step-like initial
density, as studied by the ISM for the SSEP~\cite{MMS}. 

Finally, the present model bears on the broader question of which
driven diffusive lattice gases have integrable MFT equations. Krajenbrink
and Le Doussal~\cite{KLD2026} showed that the MFT of the weakly asymmetric exclusion
process is integrable, and stated that this extends to all MFTs of
asymmetric models with quadratic mobility, such as the weakly asymmetric
inclusion process and the WAKMP model, and to their dual
versions. In the constant-diffusivity models listed above,
the advective current is proportional to the mobility, so that the total
deterministic current is $j=-\rho_x+\nu\sigma(\rho)$. (The dual
models include a weakly asymmetric zero-range process with a geometric
stationary measure, which is different from the model studied here.)
The WAZRP considered in this paper is not of that form: its drift
current $-\kappa\rho^2$ is quadratic in the density, whereas its mobility
$2\rho$ is linear. Overall,  a systematic classification of integrable driven 
lattice gases remains an open problem.

\begin{acknowledgments}
This research was supported by the Israel Science Foundation
(Grant No.~1579/25). The author used ChatGPT (OpenAI) and Claude (Anthropic) to assist with derivations, plotting, and drafting. All equations, numerical results, and claims were verified by the author through cross-model validation, limiting-case analysis, and numerical testing. The author takes full responsibility for this work.
\end{acknowledgments}

\appendix
\section{Independent checks of the mean and variance}\label{app:checks}
\subsection{Deterministic solution}

At $p=0$, the cumulative density $h$ and $Z=e^{\kappa h}$, introduced in
Sec.~\ref{sec:duality}, obey $h_t=h_{xx}+\kappa h_x^2$ and the heat equation, respectively \cite{Hopf,Cole,Whitham},
with $Z(x,0)=1+(e^\kappa-1)\Theta(x)$. Explicitly,
\begin{equation}
 Z(x,t)=\frac{1+e^\kappa}{2}+\frac{e^\kappa-1}{2}
 \erf\left(\frac{x}{2\sqrt t}\right),\qquad \rho_0=\frac{Z_x}{\kappa Z}.
 \label{eq:det}
\end{equation}
Thus $\bar{J}=1-\kappa^{-1}\ln Z(0,1)$ reproduces
Eq.~\eqref{eq:Jbar}. The positive sign of $\kappa(\rho^2)_x$ drives
the pulse to the left, so $\bar{J}<1/2$.

\subsection{Variance from the linearized FHD equation}

Write $h=h_0+N^{-1/2}h_1+\cdots$ and set $w_1=Zh_1$.
At linear order, Eq.~(\ref{eq:spde}) becomes
\begin{equation}
 \partial_t w_1=\partial_x^2w_1+Z\sqrt{2\rho_0}\,\xi,
 \qquad w_1(x,0)=0.
\end{equation}
The total mass is one in every realization and $J=1-h(0,1)$. With
the heat kernel $G(x,t)=(4\pi t)^{-1/2}e^{-x^2/(4t)}$, we obtain
\begin{equation}
 N\operatorname{Var}J
 =\frac{2}{\kappa Z(0,1)^2}\int_0^1\!\dd t\int_\R\!\dd x\,
 G(x,1-t)^2 Z(x,t)Z_x(x,t)+o(1).
 \label{eq:varintegral}
\end{equation}
Let $A=(1+e^\kappa)/2$ and $B=(e^\kappa-1)/2$, solely for this calculation.
The odd part of $Z$ drops out of the spatial integral, giving
\begin{equation}
 \int_\R G(x,1-t)^2 ZZ_x\,\dd x
 =\frac{AB}{2\pi\sqrt{1-t^2}}.
\end{equation}
Since $\int_0^1\dd t/\sqrt{1-t^2}=\pi/2$, \eqref{eq:varintegral}
equals $B/(2\kappa A)=\tanh(\kappa/2)/(2\kappa)$, in agreement with
Eq.~\eqref{eq:variance}.

\section{Conserved integrals and numerical accuracy}\label{app:conservation}

The canonical Hopf--Cole fields $\varphi=e^p$ and
$\chi=\rho e^{-p}$ used in Sec.~\ref{sec:numerics} obey
\begin{equation}
 \chi_t=\chi_{xx}+2\kappa\chi\varphi\chi_x,
 \qquad
 \varphi_t=-\varphi_{xx}+2\kappa\chi\varphi\varphi_x.
 \label{eq:hcconservation}
\end{equation}
The integrable MFT system possesses an infinite hierarchy
of conserved integrals. In addition to the total mass
$\int_\R\chi\varphi\,\dd x=1$, we monitored
the following three:
\begin{align}
 I_1&=\int_\R\chi\varphi_x\,\dd x
     =\int_\R\rho p_x\,\dd x,\label{eq:momentumcheck}\\
 I_2\equiv \mathcal H&=\int_\R\left(-\chi_x\varphi_x
       -\kappa\chi^2\varphi\varphi_x\right)\dd x,
       \label{eq:hamcheck}\\
 I_3&=\int_\R\left(-\chi_x\varphi_{xx}
       +3\kappa\chi\varphi\chi_x\varphi_x
       +\kappa^2\chi^3\varphi^2\varphi_x\right)\dd x.
       \label{eq:highercheck}
\end{align}
Here $I_1$ is the momentum associated with spatial translation
invariance, and $I_2\equiv\mathcal H$ is the unconstrained MFT Hamiltonian~\eqref{eq:ham}, without
the terminal mass-transfer constraint. The third integral is a
higher conservation law of the integrable system. Differentiating
these expressions with respect to time, substituting
Eq.~\eqref{eq:hcconservation}, and integrating by parts gives
$\dd I_1/\dd t=\dd I_2/\dd t=\dd I_3/\dd t=0$.
The boundary terms vanish when $\chi$ and its derivatives
decay at spatial infinity, while $\varphi$ approaches constants
and its spatial derivatives decay.

All three integrals were evaluated using finite-difference spatial
derivatives. We measured their temporal variation over $0.1<t<0.9$
to exclude the narrow layers near the delta-function initial density
and the terminal step in $\varphi$. The initial unit mass was
placed equally in the two cells adjacent to the origin, and the
terminal step was imposed on the same spatial grid.
For $\kappa=1$ and $\lambda=6$, the differences between the maximum
and minimum values of $(I_1,\mathcal H,I_3)$ over this time interval were
$(4.75,11.01,19.24)\times10^{-5}$ for spatial mesh spacing $\Delta x=0.025$
and 2000 time intervals, and $(1.19,2.75,4.83)\times10^{-5}$ for
$\Delta x=0.0125$ and 4000 time intervals. The approximately fourfold
reduction is consistent with the second-order interior discretization.
The maximum mass error over the entire time interval was below
$6.1\times10^{-10}$ in all runs on the finest mesh.

\end{document}